\documentclass[11pt,a4paper]{article}
\usepackage[utf8]{inputenc}
\usepackage{graphicx}
\usepackage{amsmath,amssymb,mathtools}
\usepackage{hyperref}
\usepackage{lineno}
\usepackage{pgfplots}
\hypersetup{colorlinks=true,linkcolor=blue,citecolor=blue,urlcolor=blue}
\usepackage{geometry}
\usepackage{multirow}
\usepackage{tikz}
\usepackage{tikz-3dplot}
\usepackage{quantikz}
\usepackage{braket}
\usetikzlibrary{shapes.geometric, arrows}
\date{}

\begin{document}

\title{{\bf Quantum computing of scalar field cosmology}}

\author{Babak Vakili\thanks{email:
ba.vakili@iau.ac.ir}\\\\{\small {\it
Department of Physics, CT.C., Islamic Azad
University, Tehran, Iran}}} \maketitle

\begin{abstract}
We explore the use of quantum computing methods in minisuperspace models of scalar field cosmology within a flat FRW background. Starting from the Wheeler–DeWitt constraint, we construct truncated Hamiltonians mapped onto Pauli operators and simulate them with the Variational Quantum Eigensolver. Both massless and massive scalar fields are analyzed for small cutoffs ($N=1,2,3$), allowing us to compute spectra and expectation values of basic observables. Comparison with exact diagonalization shows that shallow variational circuits reproduce ground–state energies with good accuracy, while deviations appear in more sensitive observables such as the scale factor. These results demonstrate the feasibility of implementing quantum cosmological dynamics on near–term quantum devices and provide a proof of principle for encoding Wheeler–DeWitt models within quantum computational frameworks.

\vspace{5mm}\noindent\\
PACS numbers: 98.80.Qc, 04.60.Ds, 03.67.Lx, 03.65.Ud \vspace{2mm}\noindent\\ Keywords: Quantum cosmology; Quantum computing; Variational Quantum Eigensolver; Scalar field cosmology;
\end{abstract}

\section{Introduction}

Classical and semiclassical scalar fields play a central role in modern cosmology, unified theories of interactions and also in all branches of the cosmological theories \cite{Cop}. They provide the driving mechanism for the inflationary expansion of the early universe
\cite{inf1}-\cite{Lyth}, constitute candidates for dark
energy in the form of quintessence \cite{ratra1988cosmological}-\cite{Pad}, and often appear as effective degrees of freedom
in high--energy completions of general relativity, such as string theory
compactifications. Owing to their ubiquity, scalar fields offer a natural
arena for exploring the quantum nature of the universe. Traditionally
cosmological models of inflation use a single scalar field with
a canonical kinetic term of the form $1/2 g_{\mu \nu}\partial_{\mu}\phi \partial_{\nu}\phi$ with some
particular self-interaction potential $V(\phi)$ like $1/2m^2 \phi^2$ or $\lambda \phi^4$, etc.
Such a scalar field is often known as minimally coupled to the geometry.
On the other hand, the scalar field in what is qualified
to be called the scalar–tensor theory is not simply added to the
tensor gravitational field, but comes into play through the nonminimal
coupling term \cite{Fuji}.

The canonical quantization of gravity, formulated in terms of the Wheeler--DeWitt (WDW)
equation \cite{dewitt1967quantum, kiefer2007quantum}, provides a framework
for quantum cosmology. In this approach, symmetry reduction to homogeneous and
isotropic metrics leads to the so--called minisuperspace models, where only a
finite set of degrees of freedom --- such as the scale factor and homogeneous
scalar fields --- are quantized. Despite their simplicity, minisuperspace
models have been extensively used to address fundamental questions such as
initial conditions of the universe, the problem of time, and singularity
resolution \cite{kiefer2012quantum, bojo2015loop}.

In parallel, rapid progress in quantum information science has opened the
possibility of simulating physical systems on quantum computers
\cite{feynman1982simulating, georgescu2014quantum}. Near--term devices,
operating in the noisy intermediate--scale quantum regime, have
already demonstrated the ability to approximate ground states of many--body
Hamiltonians using hybrid algorithms such as the Variational Quantum
Eigensolver (VQE) \cite{peruzzo2014variational, kandala2017hardware}.
Recent works have explored the application of quantum algorithms to
gravitational and cosmological settings, including black hole dynamics
\cite{hashizume2022blackhole}-\cite{Chan} and simple minisuperspace
models \cite{alexeev2022quantumcosmo}-\cite{Jos}.

In this work we combine these lines of research by formulating the quantum
cosmology of a flat FRW universe coupled to a scalar field in a framework
amenable to quantum simulation. Starting from the WDW constraint,
we derive the minisuperspace Hamiltonian, map it onto a truncated oscillator
basis, and express the resulting operator in terms of Pauli matrices suitable
for qubit encoding. We then apply the VQE algorithm to compute spectra and
expectation values, comparing the results with exact diagonalization for both
massless and massive scalar field models. Our analysis provides a proof of
principle that quantum computational methods can be meaningfully employed in
quantum cosmology, and sets the stage for more refined simulations in future
work.

However, it should be noted that the purpose of this work is not to construct a complete phenomenological model of the observed universe, but rather to investigate the applicability of quantum-computing techniques to quantum cosmological systems. As a first step toward this broader objective, we consider a relatively simple FRW minisuperspace model coupled to a homogeneous scalar field. The massless case provides a particularly transparent setting in which the canonical structure, WDW quantization, and finite-dimensional quantum-computational representation can be studied in a controlled manner. We then consider a massive scalar field with a quadratic potential as an initial extension of this framework. These models are intended as test systems for developing and assessing computational strategies that may subsequently be applied to more realistic and physically involved cosmological scenarios.

Throughout this work we adopt natural units $c=\hbar=1$ and measure all quantities in reduced Planck units ($M_{\rm Pl}=1$). In this convention the scale factor variable $\alpha=\ln a$ and the scalar field $\phi$ are dimensionless, and the truncated Hamiltonian matrices appearing in later sections are therefore dimensionless as well.

\section{The model}
\label{sec:model}

We start from the Einstein--Hilbert action minimally coupled to a homogeneous scalar field \(\phi(t)\) in the FRW ansatz

\begin{equation}
ds^2=-N^2(t)dt^2 + a^2(t) d\Sigma_k^2,
\end{equation}
where \(N(t)\) is the lapse function, \(a(t)\) the scale factor and \(d\Sigma_k^2\) the metric of the maximally symmetric 3-space with curvature index \(k\in\{0,\pm1\}\). In what follows we consider only the spatially flat FRW metric for which $k=0$. For spatially compact slices we factor out the fiducial comoving volume \(V_0\). Up to the total derivatives, the minisuperspace Lagrangian  reads

\begin{equation}\label{eq:Lagrangian}
L = V_0\left[-\frac{3a\dot a^2}{N} + 3k N a - \frac{a^3\dot\phi^2}{2N} - N a^3 V(\phi)\right],
\end{equation}
from which the canonical momenta are

\begin{equation}
p_a \equiv \frac{\partial L}{\partial \dot a} = -\frac{6V_0 a\dot a}{N},\hspace{5mm}p_\phi \equiv \frac{\partial L}{\partial \dot\phi} = -\frac{V_0 a^3 \dot\phi}{N}.
\end{equation}
The primary Hamiltonian constraint is obtained via Legendre transform. After eliminating velocities we obtain
\begin{equation}\label{eq:HamConstraint}
\mathcal{C} = -\frac{p_a^2}{12V_0 a} + \frac{p_\phi^2}{2V_0 a^3} + V_0 a^3 V(\phi) - 3kV_0 a \approx 0.
\end{equation}
Physical states must satisfy the WDW constraint \(\mathcal{C}=0\) after quantization. It is convenient to work with dimensionless variables and variables that linearize kinetic prefactors. So, we take the logarithmic scale factor

\begin{equation}
\alpha := \ln a,\qquad a = e^{\alpha},
\end{equation}
the momentum conjugate to which is

\begin{equation}
\pi_\alpha = p_a\frac{\partial a}{\partial \alpha} = p_a e^{\alpha}.
\end{equation}
Expressing \eqref{eq:HamConstraint} in \((\alpha,\pi_\alpha;\,\phi,\pi_\phi)\) variables gives a quadratic kinetic form with indefinite signature

\begin{equation}\label{eq:Ham_alpha}
\mathcal{C} = -\frac{1}{12} e^{-3\alpha} \pi_\alpha^2 + \frac{1}{2} e^{-3\alpha} \pi_\phi^2 + e^{3\alpha} V(\phi) - 3k e^{\alpha}\, ,
\end{equation}
in which we set $V_0=1$. For many purposes one considers regimes where the exponential prefactors can be absorbed by suitable canonical rescalings or by expanding around a background trajectory so that the leading-order Hamiltonian becomes quadratic in new variables.

Now, let us convert the above constraint into a quadratic approximation and matrix form which is suitable for quantum computation. Assume we are interested in a regime (for example small perturbations around a classical solution or near a potential minimum) where the Hamiltonian constraint can be approximated by a quadratic form in canonical coordinates. Introduce generalized coordinates
\(q^T=(q_1,q_2)=(\alpha,\phi)\) and conjugate momenta \(p^T=(p_1,p_2)=(\pi_\alpha,\pi_\phi)\). Then, to quadratic order the constraint can be written as

\begin{equation}\label{eq:quadHam}
\mathcal{C} \approx \tfrac12\,p^{T}K p + \tfrac12\, q^{T}M q + q^{T}L + c,
\end{equation}
where \(K\) is the (symmetric) kinetic matrix with signature \((+,-)\) or \((-,+)\) depending on conventions, \(M\) the potential (mass) matrix, \(L\) linear terms (which vanish when expanding around an extremum) and \(c\) a constant. For the scalar field FRW system the indefinite sign originates from the gravitational kinetic term. Our goal is to find a linear canonical transformation (symplectic map)

\begin{equation}
Q = S q, \qquad P = (S^{-T}) p,
\end{equation}
such that in the new variables the quadratic form is diagonal, like those given in \cite{Genly Leon, Vakili}, and (after possible sign reordering) takes the oscillator structure 

\begin{equation}\label{eq:HOminusHO}
\mathcal{C} = \varepsilon\left(\tfrac12 P_1^2 + \tfrac{1}{2}\Omega_1^2 Q_1^2\right) - \left(\tfrac12 P_2^2 + \tfrac{1}{2}\Omega_2^2 Q_2^2\right) + \mathcal{O}(\text{higher order}),
\end{equation}
where \(\varepsilon=\pm1\) accounts for an overall sign choice and either \(\Omega_i^2\) can be positive (harmonic oscillator) or negative (inverted oscillator). Concretely, this is achieved by simultaneously diagonalizing the pair \((K,M)\) with a congruence transformation that preserves the symplectic structure.

In practice one computes the generalized eigenvalue problem associated with the pair  \((K,M)\) as

\begin{equation}\label{Mv}
M v = \lambda K v, \qquad v\in\mathbb{R}^2.
\end{equation}
The eigenvectors \(v^{(1)},v^{(2)}\) define the columns of \(S\) (after appropriate normalization to ensure canonical Poisson brackets). After the transformation, the Hamiltonian reduces to a difference of two decoupled quadratic Hamiltonians as in \eqref{eq:HOminusHO}.

When one of the resulting frequencies satisfies \(\Omega_i^2<0\), the corresponding mode is an inverted harmonic oscillator. Two practical strategies for quantum implementation follow the literature: (i) Work with the constraint operator ${\cal C}$ directly and solve for the physical subspace by minimizing the positive-semidefinite operator \(C^2\). This avoids choosing a sign-definite Hamiltonian\footnote{Since the Hamiltonian in canonical quantum cosmology acts as a 
constraint rather than a genuine energy operator, the cost function 
$C^{2}=\langle \Psi | H^{2} | \Psi \rangle$ measures the residual of the 
WDW condition. Exact physical states give $C^{2}=0$, while in a 
truncated Hilbert space (see the next section) small nonzero values quantify the degree of 
approximation.}. The variational cost function $\mathcal{L}=\langle C^2 \rangle$, is bounded below by zero and its minimizers lie in the kernel of \(C\). (ii) Choose an internal clock, for instance the scalar field \(\phi\), and reduce the dynamics to an effective (possibly time-dependent) Hamiltonian for the remaining mode. Then simulate unitary evolution with standard methods such as VQE \cite{Tilly, Mc}. In this reduction the inverted nature appears as an unbounded potential for the evolving mode and must be handled with truncation and careful choice of ansatz.

These two complementary strategies are exactly those we will follow in the quantum-computing pipeline, that is a constrained VQE on \(C^2\) to obtain physical (constraint-satisfying) states.

\section{Quantization: massless scalar field}

In this section we turn to the explicit quantization of the FRW minisuperspace 
model. As a first step we focus on the case of a massless scalar field, which 
provides the simplest setting in which the WDW equation can be 
derived and analyzed in detail. This model allows us to establish the 
connection between the canonical formulation of quantum cosmology and its 
representation in terms of truncated oscillator bases suitable for quantum 
simulation. The methods and results obtained here will serve as the benchmark 
for the subsequent analysis of more general situations, including the massive 
scalar field.

However, it should be noted that a homogeneous,
minimally coupled massless scalar field in a spatially
flat FRW universe behaves as a stiff fluid, with the
equation of state \(p_\phi=\rho_\phi\). Consequently,
when it is the only matter source, it cannot account
for the accelerated expansion of the late-time universe
\cite{DussaultFaraoni2020}. The massless scalar-field
model adopted here is therefore not intended as a
realistic description of late-time dark energy. Rather,
it provides a simple and tractable setting in which
the canonical formulation, quantum constraint equation,
finite-dimensional Hilbert-space representation, and
quantum-computational implementation can be systematically
investigated.

To go beyond this minimal setting, we also consider a
massive scalar field with a quadratic potential. This
extension introduces additional background-dependent
terms into the effective constraint operator and allows
us to examine how the scalar-field mass and background
configuration affect the spectrum and entanglement
properties of the quantum cosmological states. A
phenomenologically realistic description of late-time
cosmic acceleration, however, would require a more
comprehensive cosmological model and is beyond the
scope of the present work.

\subsection{Wheeler--DeWitt equation}

Canonical quantization of the FRW model with a scalar field proceeds by promoting
the canonical variables to operators acting on the wave function of the universe
$\Psi(a,\phi)$. In particular, the canonical momenta are replaced as

\begin{equation}
p_a \;\longrightarrow\; -\,i \, \frac{\partial}{\partial a},
\qquad
p_\phi \;\longrightarrow\; -\,i \, \frac{\partial}{\partial \phi}.
\end{equation}
Inserting these operators into the Hamiltonian constraint

\begin{equation}
\mathcal{H} \;=\; -\,\frac{p_a^2}{12 a} \;+\; \frac{p_\phi^2}{2 a^3}
\;+\; a^3 V(\phi) \;\approx 0,
\end{equation}
yields the WDW equation $\hat{\mathcal{H}} \,\Psi(a,\phi) \;=\; 0$, that is,

\begin{equation}
\left[
\frac{1}{12 a}\,\frac{\partial^2}{\partial a^2}
\;-\;\frac{1}{2 a^3}\,\frac{\partial^2}{\partial \phi^2}
\;+\; a^3 V(\phi)
\right]\Psi(a,\phi) \;=\; 0.
\label{eq:wdw-general}
\end{equation}
In the simplest case of a massless scalar field, $V(\phi)=0$, one obtains

\begin{equation}
\left[
\frac{1}{12 a}\,\frac{\partial^2}{\partial a^2}
\;-\;\frac{1}{2 a^3}\,\frac{\partial^2}{\partial \phi^2}
\right]\Psi(a,\phi) \;=\; 0.
\label{eq:wdw-massless}
\end{equation}
By introducing the logarithmic scale variable $\alpha = \ln a$, the WDW equation
can be recast into a Klein--Gordon type equation in two dimensions
\begin{equation}
\left[
\frac{\partial^2}{\partial \alpha^2}
\;-\; 6 \,\frac{\partial^2}{\partial \phi^2}
\right]\Psi(\alpha,\phi) \;=\; 0,
\label{eq:wdw-kg}
\end{equation}
which clearly displays the hyperbolic signature of the minisuperspace metric. This structure is at the root of the oscillator representation often used in
quantum cosmology and provides a natural link to quantum simulation methods. In this strictly massless case there is no explicit quadratic potential in the $\phi$-direction; consequently, a mapping to a harmonic-oscillator Hamiltonian requires either the introduction of an auxiliary harmonic basis for truncation (a numerical device), or a quadratic expansion of the effective potential $U(\alpha,\phi)$ around a chosen background. Below we will use the second route when we need concrete oscillator frequencies for numerical examples. 
In general, after a canonical rescaling and (if necessary) a quadratic expansion of the potential around a background $(\alpha_0,\phi_0)$, the quadratic part of the constraint can be cast in an oscillator-like form. In that case one may introduce ladder operators and write the Hamiltonian schematically as

\begin{equation}
\mathcal{H} \simeq -\left(a_\alpha^\dagger a_\alpha + \tfrac{1}{2}\right)
+ \tilde{\omega}\left(a_\phi^\dagger a_\phi + \tfrac{1}{2}\right),
\end{equation}
where the effective frequency $\tilde{\omega}$ (and possible cross-terms) arise from the quadratic coefficients generated either by $V(\phi)$ or by expansion of $U(\alpha,\phi)$. The purely massless expression (no $Q^2$ terms at all) should be regarded as the limiting pedagogical case. For this purpose, let us consider the canonical variables
$(\alpha,\phi)$ together with their conjugate momenta

\begin{equation}
p_\alpha \;=\; -\,i \,\frac{\partial}{\partial \alpha}, 
\qquad
p_\phi \;=\; -\,i \,\frac{\partial}{\partial \phi}.
\end{equation}
The Hamiltonian constraint then reads

\begin{equation}
\mathcal{H} \;=\; -\,p_\alpha^2 \;+\; 6\,p_\phi^2 \;\approx 0.
\label{eq:H-constraint}
\end{equation}
Equation \eqref{eq:H-constraint} can be written in the oscillator form by
introducing creation and annihilation operators. For instance, define

\begin{equation}
a_\alpha \;=\; \frac{1}{\sqrt{2}}\left(\alpha + i p_\alpha\right),
\qquad
a_\alpha^\dagger \;=\; \frac{1}{\sqrt{2}}\left(\alpha - i p_\alpha\right),
\end{equation}
and similarly for the scalar field variable

\begin{equation}
a_\phi \;=\; \frac{1}{\sqrt{2}}\left(\phi + i p_\phi\right),
\qquad
a_\phi^\dagger \;=\; \frac{1}{\sqrt{2}}\left(\phi - i p_\phi\right).
\end{equation}
They satisfy the standard oscillator algebra

\begin{equation}
[a_\alpha, a_\alpha^\dagger] \;=\; 1, 
\qquad
[a_\phi, a_\phi^\dagger] \;=\; 1.
\end{equation}
In terms of these operators, the minisuperspace Hamiltonian can be expressed as

\begin{equation}
\mathcal{H} \;=\; -\,\left(a_\alpha^\dagger a_\alpha + \tfrac{1}{2}\right)
\;+\; 6\left(a_\phi^\dagger a_\phi + \tfrac{1}{2}\right).
\label{eq:H-oscillator}
\end{equation}
This oscillator representation highlights the indefinite nature of the
minisuperspace metric: the ``scale factor'' degree of freedom $\alpha$,
contributes with a negative sign, while the scalar field sector contributes
positively. Such a structure naturally leads to interpreting the WDW equation
as a balance condition between excitations of two oscillators. 

This form is particularly convenient for applying methods of quantum computing,
since oscillator Hamiltonians can be truncated and mapped to finite-dimensional
qubit systems via bosonic encodings. The mapping of oscillator degrees of freedom to qubit registers can be 
implemented using standard techniques such as the Jordan--Wigner 
transformation \cite{jordan1928pauli} or more general qubit--oscillator 
encodings developed for quantum simulations \cite{somma2002quantum, 
seeley2012bravyi}. These mappings allow the truncated oscillator basis 
to be represented in terms of Pauli operators acting on qubits, thereby 
making the Hamiltonian accessible to quantum algorithms.
In the following sections we will discuss the truncation scheme and
the mapping of the Hamiltonian \eqref{eq:H-oscillator} onto a qubit register.

\subsection{Truncation and qubit encoding}

The oscillator Hamiltonian \eqref{eq:H-oscillator} acts on an infinite-dimensional
Fock space spanned by the number states

\begin{equation}
|n_\alpha, n_\phi\rangle \;=\; |n_\alpha\rangle \otimes |n_\phi\rangle,
\qquad 
n_\alpha, n_\phi \in \mathbb{N}_0.
\end{equation}
In order to implement the model on a quantum computer, it is necessary to
truncate this space to a finite-dimensional Hilbert space. A natural choice is
to impose cutoffs $N_\alpha$ and $N_\phi$ such that

\begin{equation}
n_\alpha \leq N_\alpha, 
\qquad 
n_\phi \leq N_\phi,
\end{equation}
so that the total Hilbert space has dimension

\begin{equation}
\dim \mathcal{H}_{\text{trunc}} \;=\; (N_\alpha+1)(N_\phi+1).
\end{equation}
Within this truncated space, the Hamiltonian operator
\eqref{eq:H-oscillator} becomes a finite-dimensional matrix. 
In the untruncated Fock basis $\{|n_\alpha\rangle\otimes|n_\phi\rangle\}_{n_\alpha,n_\phi\in\mathbb{N}_0}$,
the non-vanishing matrix elements are generated by the identities

\begin{align}
\langle n'|Q|n\rangle &= \frac{1}{\sqrt{2}}\Big(\sqrt{n+1}\,\delta_{n',\,n+1}+\sqrt{n}\,\delta_{n',\,n-1}\Big), \\
\langle n'|P|n\rangle &= \frac{1}{i\sqrt{2}}\Big(\sqrt{n+1}\,\delta_{n',\,n+1}-\sqrt{n}\,\delta_{n',\,n-1}\Big), \\
\langle n'|Q^2|n\rangle &= \tfrac{1}{2}\!\left(\sqrt{(n+1)(n+2)}\,\delta_{n',\,n+2} + (2n+1)\delta_{n',\,n} + \sqrt{n(n-1)}\,\delta_{n',\,n-2}\right), \\
\langle n'|P^2|n\rangle &= \tfrac{1}{2}\!\left(-\sqrt{(n+1)(n+2)}\,\delta_{n',\,n+2} + (2n+1)\delta_{n',\,n} - \sqrt{n(n-1)}\,\delta_{n',\,n-2}\right).
\end{align}
Therefore,

\begin{equation}
\langle n'_\alpha n'_\phi|Q_\alpha Q_\phi|n_\alpha n_\phi\rangle
= \langle n'_\alpha|Q_\alpha|n_\alpha\rangle \,\langle n'_\phi|Q_\phi|n_\phi\rangle,\end{equation}

\begin{equation}
\langle n'_\alpha n'_\phi|Q_\mu^2|n_\alpha n_\phi\rangle
= \delta_{n'_{\bar\mu},n_{\bar\mu}}\,
\frac{1}{2}\big(\sqrt{(n_\mu\!+\!1)(n_\mu\!+\!2)}\,\delta_{n'_\mu,n_\mu+2}
+(2n_\mu\!+\!1)\delta_{n'_\mu,n_\mu}
+\sqrt{n_\mu(n_\mu\!-\!1)}\,\delta_{n'_\mu,n_\mu-2}\big),
\end{equation}
and similarly for $P_\mu^2$.
Truncation to $n_\mu\le N_\mu$ gives a finite matrix which we then map to qubits by binary encoding. The action of the
ladder operators is given by
\begin{equation}
a_\alpha |n_\alpha\rangle \;=\; \sqrt{n_\alpha}\,|n_\alpha-1\rangle, 
\qquad
a_\alpha^\dagger |n_\alpha\rangle \;=\; \sqrt{n_\alpha+1}\,|n_\alpha+1\rangle,
\end{equation}
and similarly for $a_\phi, a_\phi^\dagger$. Also, the bosonic ladders for each mode are:
$a_\mu=(Q_\mu+iP_\mu)/\sqrt{2}$ and $a_\mu^\dagger=(Q_\mu-iP_\mu)/\sqrt{2}$,
$\mu\in\{\alpha,\phi\}$.
In the truncated Fock basis $\{|n_\alpha\rangle\otimes|n_\phi\rangle\,:\,n_\alpha,n_\phi\in\{0,1\}\}$
the operators read

\begin{equation}
Q_\mu=\frac{a_\mu+a_\mu^\dagger}{\sqrt{2}},\qquad
P_\mu=\frac{a_\mu-a_\mu^\dagger}{i\sqrt{2}}.
\end{equation}
To encode this finite-dimensional Hilbert space into qubits, one may adopt the
binary encoding scheme, in which the occupation number $n$ is represented in
binary on a register of $\lceil \log_2(N+1)\rceil$ qubits. For instance, if
$N_\alpha=N_\phi=3$, then four qubits are sufficient to represent the truncated
Hilbert space. Depending on the available quantum hardware, different schemes can also be employed to encode the truncated oscillator 
basis into qubit registers. In unary encodings, each occupation number 
is represented by the position of a single excited qubit, leading to 
simpler operator actions at the cost of more qubits. In contrast, Gray 
code encodings use binary representations in which successive states 
differ by only one bit, thereby minimizing qubit resources but requiring 
more involved gate constructions \cite{whitfield2011simulation, 
wang2020hamiltonian}.

The Hamiltonian matrix in the truncated Fock basis can be mapped to a qubit
Hamiltonian using standard operator encodings. This procedure yields a qubit Hamiltonian of the form

\begin{equation}\label{Pau}
H_{\text{qubit}} \;=\; \sum_j c_j \, P_j,
\end{equation}
where each $P_j$ is a tensor product of Pauli operators acting on the qubit
register and $c_j$ are real coefficients determined by the oscillator
truncation. This qubit representation provides the starting point for quantum simulation
of minisuperspace dynamics, as it enables the application of VQE.

\subsection{Quantum computing}

Once the qubit Hamiltonian $H_{\text{qubit}}$ is obtained, one can employ
quantum algorithms to extract physical information such as the spectrum,
wavefunctions or dynamical properties of the minisuperspace model.
In this work, we focus on the widely studied quantum algorithm VQE. The VQE algorithm is a hybrid quantum--classical method particularly well-suited
for near-term noisy quantum devices. The idea is to prepare a trial wavefunction
$|\psi(\vec{\theta})\rangle$ on a quantum computer, parameterized by a set of
classical variables $\vec{\theta}$. The expectation value of the Hamiltonian is
measured as
\begin{equation}
E(\vec{\theta}) \;=\; \langle \psi(\vec{\theta}) | H_{\text{qubit}} |
\psi(\vec{\theta}) \rangle,
\end{equation}
and a classical optimizer updates $\vec{\theta}$ in order to minimize
$E(\vec{\theta})$. The procedure converges to an approximation of the ground
state energy and wavefunction. Excited states may be accessed by employing
orthogonality constraints or subspace expansion techniques. For the truncated minisuperspace Hamiltonian, the VQE method provides a
practical means to approximate the low-lying eigenvalues, which correspond
to the most physically relevant quantum cosmological states.

To make the above discussion concrete, we now present some simple examples
based on a truncated minisuperspace Hamiltonian. For illustration, let us
restrict the Hilbert space of both the scale factor and the scalar field to
$N$ basis states, i.e. $N_{\alpha} = N_{\phi} = N$. The total Hilbert space
dimension is therefore $(N_{\alpha}+1) \times (N_{\phi}+1) = (N+1)^2=M$, which can be
encoded in $N$ qubits. Within this truncation, the Hamiltonian $H_{\text{mini}}$ can be represented
as a $M \times M$ Hermitian matrix. This means that, after appropriate scaling
and discretization, one may obtain a Hamiltonian of the schematic form
\begin{equation}
H_{\text{trunc}} =
\begin{pmatrix}
h_{11} & h_{12} & ... & h_{1M} \\
h_{12}^* & h_{22} & ... & h_{2M} \\
... & ... & ... & ... \\
h_{1M}^* & h_{2M}^* & ... & h_{MM}
\end{pmatrix},
\end{equation}
with real diagonal entries and complex-conjugate off-diagonal elements.
The precise values depend on the chosen discretization of derivatives
and the scalar potential $V(\phi)$. In order to go from the physical model to a concrete truncated matrix and to avoid any ambiguity about the origin of the numbers in the truncated Hamiltonian,
we derive them from a quadratic expansion of the minisuperspace constraint around a
background $(\alpha_0,\phi_0)$. Starting from the constraint (\ref{eq:Ham_alpha}), we expand $U(\alpha,\phi):=e^{3\alpha}V(\phi)-3k e^\alpha$, to second order around
$(\alpha_0,\phi_0)$ as 

\begin{align}
U(\alpha,\phi) \approx 
U_0 + U_\alpha\,\delta\alpha + U_\phi\,\delta\phi 
+ \tfrac{1}{2}U_{\alpha\alpha}\,\delta\alpha^2 
+ U_{\alpha\phi}\,\delta\alpha\,\delta\phi
+ \tfrac{1}{2}U_{\phi\phi}\,\delta\phi^2,
\end{align}
with derivatives evaluated at $(\alpha_0,\phi_0)$.  Then, perform a linear symplectic transformation to canonical normal
modes $(Q_\alpha,P_\alpha)$ and $(Q_\phi,P_\phi)$ so that, to quadratic order

\begin{equation}
C_{\text{quad}}
= -\frac{1}{2}\!\left(P_\alpha^2+\omega_\alpha^2 Q_\alpha^2\right)
 + \frac{1}{2}\!\left(P_\phi^2+\omega_\phi^2 Q_\phi^2\right)
 + \kappa\, Q_\alpha Q_\phi + \text{const.}
\label{eq:Cquad}
\end{equation}
Here $\omega_{\alpha,\phi}^2$ and the bilinear coupling $\kappa$ are determined by the Hessian
matrix of $U$ at $(\alpha_0,\phi_0)$:

\begin{equation}
\omega_\alpha^2 \propto \partial_\alpha^2 U|_0,\quad
\omega_\phi^2 \propto \partial_\phi^2 U|_0,\quad
\kappa \propto \partial_\alpha\partial_\phi U|_0.
\end{equation}
Note that $\kappa\neq0$, generically when one expands around $\phi_0\neq0$,
or includes curvature cosmological terms mixing $\alpha$ and $\phi$.
This is the precise physical source of off-diagonal entries in the truncated matrix.

The quadratic reduction leading to \eqref{eq:Cquad} follows by simultaneously
diagonalizing the kinetic and potential forms of the minisuperspace constraint,
see Eqs.~(\ref{eq:quadHam})--(\ref{Mv}). Concretely, one solves the generalized eigen-problem
$M v=\lambda K v$ for the pair $(K,M)$ and builds a symplectic matrix $S$ from the
eigenvectors so that $(Q,P)=(S q, S^{-T} p)$ yields decoupled blocks with opposite
signatures. This makes transparent the origin of inverted-oscillator pieces,
and how mixed terms arise from $U(\alpha,\phi)$ after expansion around
$(\alpha_0,\phi_0)$. The constrained nature of the problem is then addressed either
by minimizing $\langle C^2\rangle$ (constraint VQE) or by deparametrizing with an
internal time (e.g., $\phi$) to obtain a reduced physical Hamiltonian.

\subsubsection{Truncation with $N=1$}
With \eqref{eq:Cquad} and for a representative (but reproducible) choice $\omega_\alpha=1.0$, $\omega_\phi=1.3$, $\kappa=0.4$, let us consider the minimal truncation: $N_\alpha=N_\phi=1$. Truncating to $0\le n_\alpha,n_\phi\le 1$ gives a four-dimensional space with basis

\begin{equation}\label{basis}
\mathcal{B}_4=\{|00\rangle,|01\rangle,|10\rangle,|11\rangle\}.
\end{equation}
Within this subspace,

\begin{equation}
Q \mapsto \tfrac{1}{\sqrt{2}}\,\sigma_x, \qquad
P \mapsto \tfrac{1}{\sqrt{2}}\,\sigma_y,
\end{equation}
and therefore

\begin{equation}
Q^2 \mapsto \tfrac{1}{2} I,\qquad P^2 \mapsto \tfrac{1}{2} I.
\end{equation}
Inserting these into $C_{\text{quad}}$ yields

\begin{equation}
C_{\text{trunc}}^{(1,1)} \;=\;\tfrac{1}{4}(\omega_\phi^2-\omega_\alpha^2)I\otimes I
+ \frac{\kappa}{2}\,\sigma_x\otimes\sigma_x.
\end{equation}
Thus, in the minimal truncation the quadratic local terms reduce to an overall energy shift, while the interaction produces a nontrivial $\sigma_x\otimes\sigma_x$ coupling. Thus, the $4\times4$ matrix of $C_{\text{quad}}$ in the ordered basis (\ref{basis}) becomes

\begin{equation}
C_{\text{trunc}} \;=\;
\begin{pmatrix}
0.1725 & 0      & 0      & 0.2 \\
0      & 0.1725 & 0.2    & 0   \\
0      & 0.2    & 0.1725 & 0   \\
0.2    & 0      & 0      & 0.1725
\end{pmatrix}.
\label{eq:our-4x4}
\end{equation}
In this minimal truncation, the local quadratic pieces contribute an overall energy shift,
while the mixed term $Q_\alpha Q_\phi$ generates the off-diagonal couplings responsible
for entangling the two registers.

Now, according to (\ref{Pau}), any $4 \times 4$ Hermitian matrix can be expanded in terms of two-qubit Pauli
operators

\begin{equation}
H_{\text{trunc}} = \sum_{i,j=0}^3 c_{ij} \; \sigma_i \otimes \sigma_j,\qquad
c_{ij}=\tfrac{1}{4}\,\mathrm{Tr}\!\left[(\sigma_i\otimes\sigma_j)\,C_{\text{trunc}}\right],
\end{equation}
where $\{\sigma_0,\sigma_1,\sigma_2,\sigma_3\} = \{I,X,Y,Z\}$ are the Pauli
matrices and $c_{ij} \in \mathbb{R}$, are expansion coefficients.
This decomposition allows the Hamiltonian to be directly implemented on a
quantum processor, since expectation values of Pauli operators can be
measured efficiently. For the minimal truncation, one finds
\begin{equation}
C_{\text{trunc}}^{(1,1)} \;=\; c_{00}\,I\otimes I \;+\; c_{11}\,X\otimes X,
\qquad
c_{00}=\tfrac{1}{4}(\omega_\phi^2-\omega_\alpha^2),\quad
c_{11}=\tfrac{\kappa}{2}.
\label{C}
\end{equation}
Therefore, the specific matrix \eqref{eq:our-4x4} takes the following form in terms of the exact Pauli decomposition at two levels per mode

\begin{equation}
C_{\text{trunc}}
\;=\; 0.1725\, I\otimes I \;+\; 0.2000\, X\otimes X.
\label{eq:pauli-decomp-4x4}
\end{equation}
Hence, a two-string Pauli pool suffices for VQE on this toy truncation; larger cutoffs
introduce additional $Z$ and $Y$-type terms as expected. Diagonalization yields two degenerate pairs of eigenvalues

\begin{align}\label{vectors}
E_{0} &= -0.0275, & 
\ket{\psi_{0}}=\ket{\Phi^{-}} &= \tfrac{1}{\sqrt{2}}\!\left(|00\rangle-|11\rangle\right),\\[6pt]
E_{1} &= -0.0275, & 
\ket{\psi_{1}}=\ket{\Psi^{-}} &= \tfrac{1}{\sqrt{2}}\!\left(|01\rangle-|10\rangle\right),\\[6pt]
E_{2} &= \;\;0.3725, & 
\ket{\psi_{2}}=\ket{\Psi^+} &= \tfrac{1}{\sqrt{2}}\!\left(|01\rangle+|10\rangle\right),\\[6pt]
E_{3} &= \;\;0.3725, & 
\ket{\psi_{3}}=\ket{\Phi^+} &= \tfrac{1}{\sqrt{2}}\!\left(|00\rangle+|11\rangle\right).
\end{align}
These results demonstrate that the truncated Hamiltonian
effectively couples the basis states into Bell-like superpositions.
The appearance of doubly-degenerate eigenvalues reflects the simple
structure of Eq.~(\ref{eq:pauli-decomp-4x4}), where only the $I\otimes I$ and $X\otimes X$
terms contribute. This makes the model particularly well-suited for
demonstration of quantum simulation algorithms such as VQE, since a
minimal two-qubit entangling ansatz suffices to reproduce the exact
ground state.

The structure of the eigenstates can be understood directly from the
effective two-qubit operator. In the minimal truncation, the local
quadratic contributions give only an overall energy shift, whereas the
mixed term in the minisuperspace constraint produces the coupling
$X\otimes X$. More precisely, this coupling originates from the
quadratic mixed contribution proportional to
$\kappa Q_\alpha Q_\phi$ in Eq.~(\ref{eq:Cquad}). Since
$Q_\mu\mapsto X/\sqrt{2}$ in the two-level truncation, this term
becomes $(\kappa/2)X\otimes X$. Thus, the correlations between the
two registers are induced by the mixed dependence of the effective
minisuperspace potential on $\alpha$ and $\phi$, encoded in the
coefficient $\kappa$.

For $\kappa>0$, the lowest eigenvalue is $E_0=c_{00}-\kappa/2$, and its eigenspace is two-fold degenerate: $\mathcal{H}_0=\mathrm{span}\left\{|\Phi^-\rangle,|\Psi^-\rangle\right\}$. Although both basis vectors are maximally entangled Bell states,
the degeneracy has an important consequence: an arbitrary normalized
ground state need not be maximally entangled. In fact, a general
normalized vector in the ground-state subspace can be written as

\begin{equation}
|\psi_0\rangle=a|\Phi^-\rangle+b|\Psi^-\rangle,\qquad |a|^2+|b|^2=1.
\end{equation}
For this state, the concurrence is

\begin{equation}
\mathcal{C}(|\psi_0\rangle)=|a^2-b^2|.
\end{equation}
Consequently, the Bell basis states have unit concurrence, whereas
other superpositions within the same degenerate eigenspace can have
smaller concurrence. For example, choosing
$a=b=1/\sqrt{2}$ gives

\begin{equation}
|\psi_0\rangle=\frac{1}{\sqrt{2}}\left(|\Phi^-\rangle+|\Psi^-\rangle\right)=|+\rangle\otimes|-\rangle,
\end{equation}
which is a separable state.

Therefore, the mixed minisuperspace coupling determines the
correlated structure of the truncated operator and admits maximally
entangled Bell eigenvectors. However, owing to the degeneracy of the
lowest eigenvalue, maximal entanglement is not uniquely imposed on
every possible ground state. The entanglement of a state selected
within this eigenspace may depend on the variational ansatz,
initialization, and optimization procedure.

As a proof of principle, consider running the VQE
on the truncated Hamiltonian. The variational ansatz may be chosen as a
hardware-efficient two-qubit circuit with several rotation and entangling
layers. The cost function

\begin{equation}
E(\vec{\theta}) \;=\; \langle \psi(\vec{\theta}) | H_{\text{trunc}} |\psi(\vec{\theta}) \rangle,
\end{equation}
is minimized iteratively by a classical optimizer.
Numerical simulations confirm that the VQE converges to the lowest eigenvalue
of $H_{\text{trunc}}$ within a few iterations, even in the presence of moderate
noise. This validates the approach of applying quantum algorithms to
quantum cosmological Hamiltonians. The quadratic expansion is valid in a neighborhood of $(\alpha_0,\phi_0)$
where higher derivatives of $U$ are small; its physical interpretation should be tied to the
chosen background (e.g., near a potential minimum or a slow-roll segment).
Truncation to $n_\mu\le N_\mu$ introduces a controllable error that decays as the
occupation probability leaking beyond $N_\mu$; in practice, one monitors convergence
of low-lying eigenvalues and observables with increasing cutoffs $(N_\alpha,N_\phi)$.
Inverted-oscillator instabilities are tamed either by the $C^2$-minimization route
(bounded cost) or by a deparametrized unitary evolution for the positive-sign sector.

Let us now consider a VQE demonstration for the $N=1$ truncation described above. We perform a proof-of-principle VQE
simulation for the $4\times4$ truncated Hamiltonian of Eq. (\ref{eq:our-4x4}), whose exact diagonalization yields the ground-state energy
$E_{\rm exact} = -0.0275$, and the corresponding normalized ground state
$\ket{\psi_{\rm exact}}$ given in (\ref{vectors}). For the VQE implementation we employed a hardware--efficient ansatz 
consisting of local $R_y$ rotations followed by an entangling CNOT gate as

\begin{equation}
U(\boldsymbol{\theta}) = \big(R_y(\theta_3)\otimes R_y(\theta_4)\big)\;
\mathrm{CNOT}_{0\to1}\;\big(R_y(\theta_1)\otimes R_y(\theta_2)\big),
\end{equation}
acting on the initial state $\ket{00}$. This choice is not unique but provides a shallow 
circuit that balances expressibility and trainability, making it a 
commonly used ansatz in NISQ applications \cite{kandala2017hardware}. 
Alternative circuit structures could also be employed, depending on the 
available quantum hardware and the desired trade--off between accuracy 
and noise resilience. This circuit has four variational
parameters $\boldsymbol{\theta}=(\theta_1,\dots,\theta_4)$. To classical optimization we emulate the quantum statevector
exactly on a classical computer and evaluate the energy $E(\boldsymbol{\theta}) =
\langle 00|U(\boldsymbol{\theta})^\dagger H U(\boldsymbol{\theta})|00\rangle$.
The minimization is performed with the Nelder--Mead algorithm \cite{nelder1965simplex}, a gradient-free 
simplex method that is well suited for low-dimensional parameter spaces, implemented via scientific library \texttt{scipy.optimize.minimize}. As the results the VQE optimization converges to

\begin{equation}
E_{\rm VQE} = -0.02750000,
\end{equation}
in agreement with the exact ground-state energy. The optimal parameters (found numerically) are

\begin{equation}
\boldsymbol{\theta} \approx (4.4155,\;3.1475,\;7.8732,\;1.5909).
\end{equation}
The absolute value of the overlap between the VQE state and the exact ground state is

\begin{equation}
|\langle\psi_{\rm exact}|\psi_{\rm VQE}\rangle| \approx 0.14793,
\end{equation}
corresponding to a state fidelity $F\approx 0.0219$. Therefore, while the VQE procedure recovers the correct
ground-state energy (within numerical precision), the low fidelity
indicates that the variational ansatz finds a state with the same energy
but with significantly different wavefunction structure reflecting the limited expressibility of the chosen ansatz. This can be
caused by the degeneracy/pseudo-degeneracy present in the spectrum and/or
by the limited expressibility of the chosen ansatz. For demonstration on
actual quantum hardware one should increase the expressibility of the
ansatz (add entangling layers) and employ state-preparation techniques
targeting the desired symmetry sector. To improve expressibility we consider a deeper circuit with two entangling
layers, consisting of six variational parameters

\begin{equation}
U(\boldsymbol{\theta}) =
\big(R_y(\theta_5)\otimes R_y(\theta_6)\big)\;
\mathrm{CNOT}_{0\to1}\;
\big(R_y(\theta_3)\otimes R_y(\theta_4)\big)\;
\mathrm{CNOT}_{0\to1}\;
\big(R_y(\theta_1)\otimes R_y(\theta_2)\big),
\end{equation}
acting on the reference state $\ket{00}$. In this case the classical simulation of the VQE loop with Nelder--Mead optimization yields again

\begin{equation}
E_{\rm VQE} = -0.02750000,\end{equation}
in agreement with the exact diagonalization value $E_{\rm exact}=-0.0275$. The optimal parameters are found to be approximately

\begin{equation}
\boldsymbol{\theta} \approx
(5.2022,\; 6.2408,\; 3.2145,\; 1.4410,\; 4.8022,\; 2.9591).
\end{equation}
The corresponding VQE ground state has a high overlap with the exact state

\begin{equation}
|\langle\psi_{\rm exact}|\psi_{\rm VQE}\rangle| \approx 0.9705,
\qquad F \approx 0.942.
\end{equation}
This demonstrates that increasing the ansatz depth significantly improves
the quality of the reconstructed eigenstate: not only is the correct
ground-state energy reproduced, but the wavefunction itself is captured with
high fidelity. This example highlights the balance between ansatz complexity
and resource requirements in practical VQE simulations.

It is important to note that the ground state of the minimal
truncation is two-fold degenerate. Consequently, the overlap with
a single chosen Bell eigenvector does not, by itself, provide a
complete measure of the accuracy of the variational state. A more
appropriate measure is the fidelity with the entire ground-state
subspace. Defining the projector

\begin{equation}
P_0=|\Phi^-\rangle\langle\Phi^-|+|\Psi^-\rangle\langle\Psi^-|,
\label{Proj}
\end{equation}
we introduce the subspace fidelity

\begin{equation}
F_{\mathrm{sub}}=\langle\psi_{\mathrm{VQE}}|P_0|\psi_{\mathrm{VQE}}\rangle.
\end{equation}
This quantity measures the weight of the variational state in the
exact ground-state subspace and is independent of the particular
choice of basis within that subspace. It therefore provides a more
reliable assessment of VQE performance in the presence of
degenerate ground states.

\begin{figure}[h]
\centering
\includegraphics[width=0.60\textwidth]{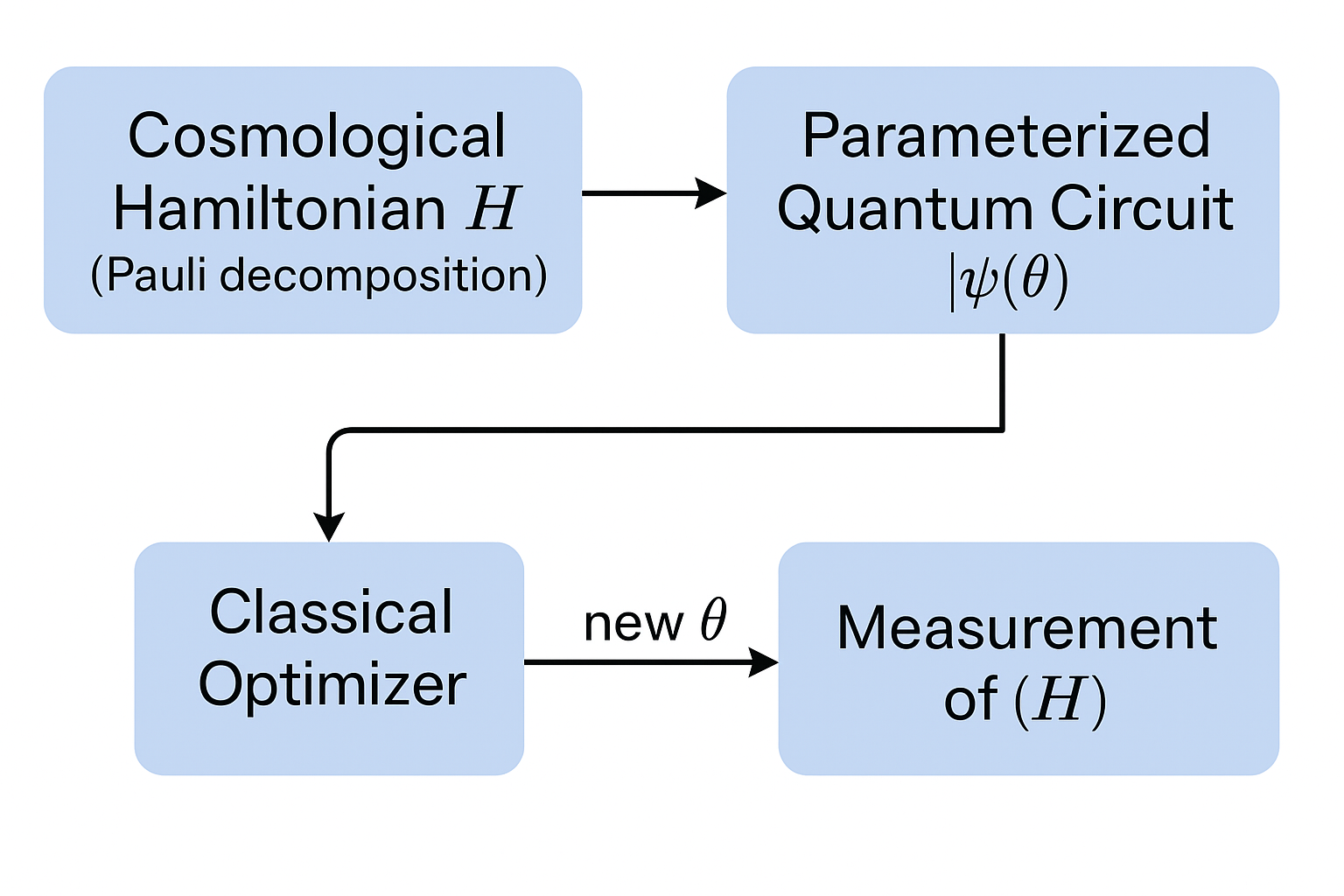}
\caption{Flowchart of the VQE applied to the FRW minisuperspace Hamiltonian. The quantum processor prepares variational states and measures expectation values, while the classical computer updates the parameters to minimize the energy.}
\label{fig1}
\end{figure}

While this example is highly simplified, it demonstrates the feasibility of
mapping minisuperspace quantum cosmology models onto qubit Hamiltonians and
analyzing them using quantum computing methods. Larger truncations
($N_{\alpha}, N_{\phi} \ge 2$) naturally require more qubits but follow the
same procedure, paving the way for systematic exploration on both simulators
and near-term quantum hardware. For $N_\mu\ge 2$, the matrices $Q_\mu$ and $P_\mu$ become tridiagonal and pentadiagonal, respectively, with couplings between states differing by $\Delta n=\pm 2$. The general procedure is:

\begin{enumerate}
\item Choose $V(\phi)$, $k$ and background $(\alpha_0,\phi_0)$; compute Hessian entries.
\item Canonically normalize to obtain $(\omega_\alpha,\omega_\phi,\kappa)$.
\item Construct $Q_\mu,P_\mu$ in the truncated Fock space using the formulas above.
\item Assemble $C_{\text{trunc}}$ and (optionally) add constant energy shifts.
\item Check convergence by increasing truncation levels $(N_\alpha,N_\phi)$.
\end{enumerate}
We summarize the main steps of implementing the VQE for the FRW minisuperspace Hamiltonian in Fig.~\ref{fig1}. The flowchart illustrates how the Hamiltonian, once mapped to a qubit representation, is processed through an iterative quantum-classical loop, where the quantum processor evaluates expectation values of trial states and the classical optimizer updates the variational parameters.

It should be emphasized that the variational optimization performed here is not intended to replace the WDW constraint equation $\hat {\cal H}\Psi=0$. Instead, the optimization is carried out on the finite-dimensional truncated representation of the Hamiltonian in order to assess the performance of quantum variational algorithms. The resulting eigenvalues therefore characterize the truncated operator and provide a benchmark for the quantum simulation, rather than representing exact physical solutions of the WDW constraint.

\subsubsection{Truncation with $N=2$}
For truncation level $N$ we construct the single-mode ladder operators
in the Fock basis $\{|n\rangle\}_{n=0}^N$

\begin{equation}
a=\sum_{n=0}^{N-1}\sqrt{n+1}\,|n\rangle\langle n+1|,\qquad
a^\dagger=\sum_{n=0}^{N-1}\sqrt{n+1}\,|n+1\rangle\langle n|.
\end{equation}
The canonical quadratures are then

\begin{equation}
Q=\frac{a+a^\dagger}{\sqrt{2}},\qquad
P=\frac{a-a^\dagger}{i\sqrt{2}}.
\end{equation}
For $N=2$ (three-level truncation) these matrices take the explicit form

\begin{equation}
Q=\begin{pmatrix}
0 & \tfrac{1}{\sqrt{2}} & 0\\[4pt]
\tfrac{1}{\sqrt{2}} & 0 & 1\\[4pt]
0 & 1 & 0
\end{pmatrix},\qquad
P=\begin{pmatrix}
0 & -\tfrac{i}{\sqrt{2}} & 0\\[4pt]
\tfrac{i}{\sqrt{2}} & 0 & -i\\[4pt]
0 & i & 0
\end{pmatrix}.
\end{equation}
The two-mode operators are formed by tensoring with the identity,
$Q_\alpha=Q\otimes I$, $Q_\phi=I\otimes Q$ (and similarly for $P$), and we
assemble the quadratic truncated constraint \eqref{eq:Cquad}, which yields the $9\times9$ matrix used in the numerical examples. For the parameter choice $\omega_\alpha=1.0$, $\omega_\phi=1.3$, and $\kappa=0.4$, the truncated Hamiltonian for $N_\alpha=N_\phi=2$ (dimension $9$) reads
\begin{equation}
\hspace{-7mm}C_{\text{trunc}}^{(2,2)} =
\begin{pmatrix}
0.1725&0&0.243952&0&0.2000&0&0&0&0\\
0&1.5175&0&0.2000&0&0.282843&0&0&0\\
0.243952&0&0.8450&0&0.282843&0&0&0&0\\
0&0.2000&0&-0.8275&0&0.243952&0&0.282843&0\\
0.2000&0&0.282843&0&0.5175&0&0.282843&0&0.4000\\
0&0.282843&0&0.243952&0&-0.1550&0&0.4000&0\\
0&0&0&0&0.282843&0&-0.3275&0&0.243952\\
0&0&0&0.282843&0&0.4000&0&1.0175&0\\
0&0&0&0&0.4000&0&0.243952&0&0.3450
\end{pmatrix},
\end{equation}
diagonalization of which yields the eigenvalues (ascending order)

\begin{align}
E=\{&-0.925379418,\,-0.441605795,\,-0.295023057,\,-0.057606975,\,
0.118923513,\,\nonumber\\
&0.725973592,
1.165025166,\,
1.206815665,\,
1.607877309
\}.
\end{align}
The normalized ground-state and first-excited-state eigenvectors
in the Fock basis are found to be

\begin{equation}
|\psi_0\rangle \simeq -0.051300\,|01\rangle+0.965249\,|10\rangle-0.239462\,|12\rangle-0.091220\,|21\rangle,
\end{equation}
and

\begin{equation}
|\psi_1\rangle \simeq 0.059530\,|00\rangle+0.039484\,|02\rangle-0.230949\,|11\rangle+0.953806\,|20\rangle-0.178365\,|22\rangle.
\end{equation}
To compare the ground-state sector at the two truncation
levels, we embed the degenerate ground-state subspace of
the $N=1$ truncation into the nine-dimensional Hilbert
space of the $N=2$ truncation. Since the ground state at
$N=1$ is twofold degenerate, a comparison with a single
chosen eigenvector would depend on an arbitrary choice
of basis within this degenerate subspace. We therefore
introduce the projector $P_0^{(N=1)}$ as in (\ref{Proj}). The overlap with the embedded ground-state subspace is
then quantified by

\begin{equation}
F_{\mathrm{sub}}^{(j)}=\langle\psi_j^{(N=2)}|P_0^{(N=1)}|\psi_j^{(N=2)}\rangle.
\end{equation}
For the ground state and the first excited state of the
$N=2$ truncation, we obtain, respectively,

\begin{equation}
F_{\mathrm{sub}}^{(0)}\simeq 0.93434,\qquad F_{\mathrm{sub}}^{(1)}\simeq 0.05688.
\end{equation}
Thus, the ground state at $N=2$ retains a substantial
overlap with the ground-state subspace of the $N=1$
truncation, whereas the first excited state has a much
smaller overlap with this subspace. This comparison
illustrates how increasing the truncation modifies the
low-energy eigenstates and highlights the importance
of checking convergence with respect to the truncation
level before drawing physical conclusions.

The availability of the eigenvectors in the higher-dimensional
truncation allows us to investigate the entanglement between
the two minisuperspace degrees of freedom, namely the scale
factor mode and the scalar-field mode. In contrast to the
minimal truncation, where the eigenstates can be expressed
in terms of two-qubit Bell states, the present three-level
description provides a more general setting for studying
mode entanglement.

For a general pure state in the bipartite truncated Hilbert space, we write

\begin{equation}
|\psi\rangle=\sum_{n,m=0}^{2}c_{nm}|n\rangle_\alpha|m\rangle_\phi.
\end{equation}
The reduced density matrix of the scale-factor mode is
obtained by tracing out the scalar-field degree of freedom: $\rho_\alpha=\operatorname{Tr}_\phi\left(|\psi\rangle\langle\psi|\right)$. Equivalently, introducing the coefficient matrix

\begin{equation}
\mathsf{C}=
\begin{pmatrix}
c_{00}&c_{01}&c_{02}\\
c_{10}&c_{11}&c_{12}\\
c_{20}&c_{21}&c_{22}
\end{pmatrix},
\end{equation}
the reduced density matrix can be written as $\rho_\alpha=\mathsf{C}\mathsf{C}^\dagger$. The entanglement between the two modes is quantified by
the von Neumann entropy

\begin{equation}
S_{\alpha}=-\operatorname{Tr}\left(\rho_\alpha\log_2\rho_\alpha\right).
\end{equation}
For a pure bipartite state, this entropy is equal to that
of the scalar-field mode, $S_\alpha=S_\phi$.

Applying this procedure to the ground state obtained from
the $N_\alpha=N_\phi=2$ truncation, we find that the
eigenvalues of the reduced density matrix are

\begin{equation}
\operatorname{spec}(\rho_\alpha^{(0)})=\{0.989047,\;0.010953,\;0\}.
\end{equation}
Consequently, the entanglement entropy of the ground state is

\begin{equation}
S_\alpha^{(0)}=S_\phi^{(0)}\simeq 0.087045\ {\rm bits}.
\end{equation}
This result indicates that the ground state is predominantly
close to a product state, although a small but nonzero
amount of entanglement is generated by the bilinear
interaction between the two modes.

We have also examined the first excited state. In this case,
the reduced density matrix has the eigenvalue spectrum

\begin{equation}
\operatorname{spec}(\rho_\alpha^{(1)})=\{0.944194,\;0.053337,\;0.002468\},
\end{equation}
leading to

\begin{equation}
S_\alpha^{(1)}=S_\phi^{(1)}\simeq 0.325153\ {\rm bits}.
\end{equation}
Thus, the first excited state exhibits a larger amount of
mode entanglement than the ground state in the present
parameter regime.

These results show that the entanglement structure of the
minisuperspace eigenstates is not necessarily maximal and
depends on the eigenstate under consideration. In
particular, the nonvanishing interaction term
$\kappa Q_\alpha Q_\phi$ generates correlations between
the scale-factor and scalar-field degrees of freedom,
while the amount of entanglement is determined by the
full structure of the corresponding eigenvectors.

It is important to distinguish this physical mode
entanglement from entanglement among the qubits used to
encode the truncated Hilbert space. The entropy calculated
above characterizes the bipartition between the two
minisuperspace modes and is therefore independent of the
particular binary encoding adopted for their numerical
representation.

We now perform a VQE test for the $N_\alpha=N_\phi=2$ truncation. The resulting $9\times9$ truncated
Hamiltonian is embedded into the top-left block of a $16\times16$ matrix acting on four qubits (basis ordered as computational bitstrings).
The embedded Hamiltonian was diagonalized exactly to provide a benchmark. Exact diagonalization of the embedded matrix yields the ground-state energy $E_{\rm exact} = -0.9253794181$. We employ a two-layer hardware-efficient ansatz on four qubits with eight
variational parameters

\begin{equation}
U(\boldsymbol{\theta}) =
\left(\bigotimes_{j=0}^3 R_y(\theta_{4+j})\right)
\left(\prod_{j=0}^2 \mathrm{CNOT}_{j\to j+1}\right)
\left(\bigotimes_{j=0}^3 R_y(\theta_{j})\right)
\left(\prod_{j=0}^2 \mathrm{CNOT}_{j\to j+1}\right),
\end{equation}
initialized on $\ket{0000}$. The energy expectation is minimized classically with the Nelder--Mead algorithm. As the results, the VQE optimization converges (Nelder--Mead, $\mathrm{nit}=2135$) to

\begin{equation}
E_{\rm VQE} = -0.8824124874,
\end{equation}
with the optimized parameters (radians) approximately

\begin{equation}
\boldsymbol{\theta} \approx (6.2752,\; 10.9956,\; 1.8576,\; 1.4227,\;
-0.0080,\; 1.5708,\; 1.5708,\; 4.7124).
\end{equation}
The variational state has a large overlap with the exact ground state

\begin{equation}
|\langle\psi_{\rm exact}|\psi_{\rm VQE}\rangle| \approx 0.96695,
\qquad F \approx 0.93499.
\end{equation}
After embedding, the Hamiltonian decomposes into 55 nonzero Pauli terms.
The dominant Pauli coefficients include, e.g.,

\begin{equation}
-0.3363\;ZZZZ,\quad -0.2931\;IZZZ,\quad 0.1941\;IIII,\quad 0.1509\;ZIII,\quad 0.1466\;IZZI,\;\dots
\end{equation}
The VQE ansatz succeeds in producing a high-fidelity approximation to the
exact ground state for the $N=2$ truncation, although the variationally
obtained energy remains slightly above the exact value. Improvements can
be achieved by increasing ansatz depth, employing gradient-based
optimizers, or using problem-tailored symmetry-preserving ansätze.

As summarized in Table~\ref{tab:massless_scalar_corrected}, VQE is able to reproduce the ground-state properties of the massless scalar field Hamiltonian with good accuracy. For the $N=1$ truncation the VQE result coincides with the exact energy within numerical precision, while for the $N=2$ case the estimated ground-state energy deviates only slightly from the exact diagonalization value. The overlap and fidelity values confirm that the VQE ansatz captures the true ground state with high accuracy. These results provide evidence that even shallow quantum circuits are sufficient to approximate the dynamics of the minisuperspace model in the massless limit.

\begin{table}[h]
\centering
\caption{Comparison of exact and VQE ground-state results for the massless scalar field. Energies are given in dimensionless units.}
\begin{tabular}{c c c c c}
\hline
Truncation & $E_{\rm exact}$ & $E_{\rm VQE}$ & Overlap $|\langle\psi_{\rm exact}|\psi_{\rm VQE}\rangle|$ & Fidelity $F$ \\
\hline
$N=1$ & $-0.02750000$    & $-0.02750000$    & $0.9705$  & $0.942$ \\
$N=2$ & $-0.92537942$    & $-0.88241249$    & $0.96695$ & $0.93499$ \\
\hline
\end{tabular}
\label{tab:massless_scalar_corrected}
\end{table}

\section{Massive scalar field: quantum computing}

While the previous sections discussed the massless case for pedagogical clarity, to make the above discussion more concrete, let us consider a simple
example of the massive scalar field FRW system with a quadratic potential

\begin{equation}
V(\phi) = \frac{1}{2} m^2 \phi^2,
\end{equation}
so that the effective potential $U(\alpha,\phi)=e^{3\alpha}V(\phi)-3k e^\alpha$, has nonzero second derivatives at a chosen background $(\alpha_0,\phi_0)$. The Hessian of $U$ then determines the oscillator frequencies $(\omega_\alpha,\omega_\phi)$ and the coupling $\kappa$ that enter the truncated Hamiltonian. This choice makes the example fully reproducible and physically concrete.
For the potential $V(\phi)=\tfrac{1}{2}m^2\phi^2$ and $k=0$, we obtain

\begin{align}
U_{\alpha\alpha}=9 e^{3\alpha_0}\tfrac{1}{2}m^2\phi_0^2,\quad
U_{\phi\phi}=e^{3\alpha_0} m^2,\quad
U_{\alpha\phi}=3 e^{3\alpha_0} m^2 \phi_0.
\end{align}
Inserting these into the procedure above fixes $(\omega_\alpha,\omega_\phi,\kappa)$, and hence the truncated Hamiltonian is fully specified with numerical values once $(\alpha_0,\phi_0,m)$ are chosen.

After the canonical rescaling discussed previously, the Hamiltonian
reduces effectively to a coupled oscillator form in the $(a,\phi)$
variables. For numerical implementation, one typically truncates the
Hilbert space by introducing a finite basis (for example, a truncated
Fock basis with a cutoff $N$). 

\subsection{Truncation with $N = 1$}
In our illustration, let us first consider the minimal truncation $N_\alpha=N_\phi=1$, which leads to a $4\times 4$ Hamiltonian matrix. We present three reproducible numerical examples obtained from the quadratic
potential \(V(\phi)=\tfrac{1}{2}m^2\phi^2\) with \(k=0\) and \(m=1\).
Using the canonical normalization one obtains the effective parameters

\begin{equation}\label{parameters}
\omega_\phi^2 = m^2,\qquad
\omega_\alpha^2 = -\tfrac{3}{4} m^2 \phi_0^2,\qquad
\kappa = \frac{3}{\sqrt{6}} m^2 \phi_0.
\end{equation}
In the minimal truncation $N_\alpha=N_\phi=1$, the truncated constraint operator
reduces to

\begin{equation}\label{Pa}
C_{\text{trunc}}^{(1,1)} = c_{00}\,I\otimes I + c_{11}\,X\otimes X,
\end{equation}
with $c_{00} =\frac{1}{4}(\omega_{\phi}^2-\omega_{\alpha}^2)$, and $c_{11}=\tfrac{\kappa}{2}$. Below we give three representative choices of the background scalar field \(\phi_0\).
We set \(m=1\) and \(\alpha_0=0\) (so that \(e^{\alpha_0}=1\)):

${\bullet}$ {\it{Case 1}}: \(\phi_0=0.0\), for which we have

\begin{equation}
\omega_\alpha^2 = 0.0,\qquad \omega_\phi^2 = 1.0,\qquad \kappa=0.0.
\end{equation}
Hence

\begin{equation}
c_{00}=0.25,\qquad c_{11}=0.0,
\end{equation}
and

\begin{equation}
C_{\text{trunc}}^{(1,1)} =
0.25\begin{pmatrix}1&0&0&0\\0&1&0&0\\0&0&1&0\\0&0&0&1\end{pmatrix},
\end{equation}with  exact spectrum

\begin{equation}
E=\{0.25,0.25,0.25,0.25\}.
\end{equation}

${\bullet}$ {\it{Case 2}}: \(\phi_0=0.5\), which yields 

\begin{equation}
\omega_\alpha^2 = -0.1875,\qquad \omega_\phi^2 = 1.0,\qquad \kappa \approx 0.612372436.
\end{equation}
Hence

\begin{equation}
c_{00}\approx 0.296875,\qquad c_{11}\approx 0.306186218,
\end{equation}
and 

\begin{equation}
C_{\text{trunc}}^{(1,1)} \approx
\begin{pmatrix}
0.296875 & 0        & 0 & 0.30618622\\[4pt]
0        & 0.296875 & 0.30618622         & 0\\[4pt]
0 & 0.30618622      & 0.296875   & 0\\[4pt]
0.30618622       & 0 & 0        & 0.296875
\end{pmatrix},
\end{equation}whose spectrum reads 

\begin{equation}
E=\{-0.009311218,\,-0.009311218,\,0.603061218,\,0.603061218\}.\end{equation}

${\bullet}$ {\it{Case 3}}: \(\phi_0=1.0\), for which one gets 

\begin{equation}
\omega_\alpha^2 = -0.75,\qquad \omega_\phi^2 = 1.0,\qquad \kappa \approx 1.224744871.
\end{equation}
Hence

\begin{equation}
c_{00}=0.4375,\qquad c_{11}\approx 0.612372436,
\end{equation}
and 

\begin{equation}
C_{\text{trunc}}^{(1,1)} \approx
\begin{pmatrix}
0.4375 & 0      & 0      & 0.61237244\\[4pt]
0      & 0.4375 & 0.61237244 & 0\\[4pt]
0      & 0.61237244 & 0.4375 & 0\\[4pt]
0.61237244 & 0 & 0 & 0.4375
\end{pmatrix},
\end{equation}upon diagonalization, we get the following spectrum 

\begin{equation}
E=\{-0.174872436,\,-0.174872436,\,1.049872436,\,1.049872436\}.\end{equation}
All three examples have the exact minimal Pauli expansion as (\ref{Pa}) with the coefficients \(c_{00}, c_{11}\) listed above. These coefficients are the
ones to feed into VQE, i.e. measure \(I\otimes I\) and \(X\otimes X\) terms.

For each case we run VQE simulations using a shallow one-layer hardware-efficient
ansatz and a deeper two-layer ansatz with two entanglers like the once in the previous section. For $\phi_0=0.0$, trivial identity-dominated Hamiltonian. Both ansätze reproduce
$E_{\rm exact}=0.25$; the one-layer ansatz yields higher overlap ($|\langle\psi_{\rm exact}|\psi_{\rm VQE}\rangle|\approx0.73$) than the two-layer.
In the second case, $\phi_0=0.5$, one-layer ansatz already suffices to recover both the ground-state energy and wavefunction with high fidelity ($E_{\rm VQE}=-0.009311218$, $F\approx0.897$).
Finally, for the case $\phi_0=1.0$, stronger coupling requires a deeper ansatz; the two-layer circuit improves fidelity substantially ($F\approx0.585$) compared to the one-layer case ($F\approx0.160$), while both reproduce the exact ground energy to numerical precision.

\begin{table}[h]
\centering
\caption{Comparison of exact and VQE ground-state results for the massive scalar field with $N=1$ truncation. Energies are given in dimensionless units.}
\begin{tabular}{c c c c}
\hline
$\phi_{0}$ & $E_{\rm exact}$ & $E_{\rm VQE}$ & Fidelity $F$ \\
\hline
0.0 & $0.25$ & $0.25$  & $0.533$ \\
0.5 & $-0.009311218$ & $-0.009311218$ & $0.897$ \\
1.0 & $-0.174872436$ & $-0.174872436$ & $0.585$ \\
\hline
\end{tabular}
\label{tab:massive_scalar_N1}
\end{table}
The main results are summarized in table  \ref {tab:massive_scalar_N1}. These results confirm that the minimal truncation captures the qualitative spectral
features induced by the mass and background field, and demonstrate the expected
trade-off between ansatz expressibility and circuit resources for VQE.

The entanglement structure of the massive-field model at this
minimal truncation is governed by the same effective
$X\otimes X$ coupling as in the massless example. For
$\phi_0\neq 0$, the coupling $\kappa$ is nonzero, and the
ground-state eigenspace is spanned by the two Bell states
$|\Phi^-\rangle$ and $|\Psi^-\rangle$ for the positive values
of $\phi_0$ considered above. As in the massless case, the
two-fold degeneracy implies that arbitrary superpositions
within this subspace are not necessarily entangled.

In contrast, for $\phi_0=0$, one has $\kappa=0$, and the
truncated operator is proportional to the identity. All four
two-qubit states are then degenerate, and the constraint
operator does not select a preferred entangled ground state.
Thus, in the massive model, the background scalar field
controls the strength of the effective coupling between the
two registers, while the algebraic structure of the
nontrivial-coupling ground-state subspace remains the same
as in the massless minimal truncation.

\subsection{Truncation with $N = 2$}

To demonstrate the explicit structure of the truncated constraint operator,
we consider the cutoff $N_\alpha = N_\phi = 2$, so that each mode is truncated
to three levels ($n=0,1,2$) and the combined Hilbert space has dimension
$9$. The resulting $9\times 9$ operator is then embedded into a $16\times 16$
matrix acting on four qubits, enabling Pauli decomposition. The parameters are the same as in (\ref{parameters}), with $m=1$ and $\alpha_0=0$ as before. Again for the three cases mentioned in the previous subsection and with the same numerical values for the parameters, we obtain the following truncated matrices:  

${\bullet}$ {\it{Case 1}}: \(\phi_0=0.0\). 

The truncated operator reads

\begin{equation}
C_{\mathrm{trunc}}^{(2,2)}
=\begin{pmatrix}
0.25&0&0&0&0&0&0.353553&0&0\\
0&1.25&0&0&0&0&0&0.353553&0\\
0&0&0.75&0&0&0&0&0&0.353553\\
0&0&0&-0.25&0&0&0&0&0\\
0&0&0&0&0.75&0&0&0&0\\
0&0&0&0&0&0.25&0&0&0\\
0.353553&0&0&0&0&0&0&0&0\\
0&0.353553&0&0&0&0&0&1.00&0\\
0&0&0.353553&0&0&0&0&0&0.50
\end{pmatrix},
\end{equation}
with the spectrum

\begin{equation}
\begin{aligned}
E=\{&
-0.250000,\,-0.250000,\,
0.250000,\,0.250000,\,0.500000,\\
&\,0.750000,\,
0.750000,\,1.000000,\,1.500000
\}.
\end{aligned}
\end{equation}
Since $\kappa=0$, no cross--coupling terms appear. The Pauli decomposition
(after embedding in four qubits) contains about 128 nonzero terms; the dominant
contribution is the identity term with coefficient $0.25$.

The lowest eigenvalue is twofold degenerate. An
orthonormal basis for the corresponding ground-state
subspace can be chosen as

\begin{align}
|\psi_{0,1}\rangle &= |10\rangle=|1\rangle_\alpha\otimes|0\rangle_\phi,\\
|\psi_{0,2}\rangle &=\frac{|00\rangle-\sqrt{2}|20\rangle}{\sqrt{3}}=\frac{|0\rangle_\alpha-\sqrt{2}|2\rangle_\alpha}
{\sqrt{3}}\otimes|0\rangle_\phi.
\end{align}
The first excited eigenvalue, $E_1=0.25$, is also
twofold degenerate. A corresponding orthonormal basis
is given by

\begin{align}
|\psi_{1,1}\rangle &= |12\rangle=|1\rangle_\alpha\otimes|2\rangle_\phi,\\
|\psi_{1,2}\rangle &=
\frac{-|02\rangle+\sqrt{2}|22\rangle}{\sqrt{3}}=\frac{-|0\rangle_\alpha+\sqrt{2}|2\rangle_\alpha}
{\sqrt{3}}\otimes|2\rangle_\phi.
\end{align}
Since the coupling parameter vanishes at $\phi_0=0$,
the constraint operator separates into independent
contributions associated with the two minisuperspace
degrees of freedom. Accordingly, the eigenstates can
be chosen as tensor products of states belonging to
the scale-factor and scalar-field modes. 
Thus, both states are separable with respect to the
$\alpha|\phi$ bipartition, and their mode-entanglement
entropy vanishes:

\begin{equation}
S_\alpha^{(0)}=S_\phi^{(0)}=0.
\end{equation}
Similarly, the two eigenstates spanning the first
excited eigenspace can be chosen as product states,
and hence have vanishing mode-entanglement entropy.
This is consistent with the absence of an interaction
between the two modes at $\phi_0=0$.

${\bullet}$ {\it{Case 2}}: \(\phi_0=0.5\). 

The truncated operator now contains off--diagonal couplings proportional to $\kappa$:

\begin{equation}
\hspace{-5mm}C_{9\times 9} \approx
\begin{pmatrix}
0.296875&0&0&0&0.306186&0&0.419845&0&0 \\
0&1.296875&0&0.306186&0&0.433013&0&0.419845&0 \\
0&0&0.796875&0&0.433013&0&0&0&0.419845\\
0&0.306186&0&-0.109375&0&0&0&0.433013&0\\
\cdots & & & & \ddots & & & &
\end{pmatrix},
\end{equation}whose eigenvalues are 

\begin{equation}
E = \{-0.360128,\;-0.287543,\;-0.018342,\;0.154800,\;0.316663,\;0.807933,\;0.810126,\;1.853163,\;2.067076\}.
\end{equation}
In the Pauli expansion, besides the identity contribution $\approx 0.297$,
there appear $X\otimes X$--type terms with coefficients $\sim 0.306$ arising
from the $Q_\alpha Q_\phi$ coupling.

The normalized ground and the first excited states eigenvectors are approximately given by

\begin{equation}
|\psi_0\rangle\simeq -0.163081|01\rangle+0.828914|10\rangle+0.391537|12\rangle-0.364699|21\rangle,
\end{equation}
and

\begin{equation}
|\psi_1\rangle\simeq 0.430926|00\rangle-0.049276|02\rangle+0.308464|11\rangle-0.824801|20\rangle-0.190863|22\rangle.
\end{equation}
For the ground state, the eigenvalues of the reduced density
matrix are approximately

\begin{equation}
\operatorname{Spec}(\rho_\alpha^{(0)})=\{0.840399113,\;0.159600887,\;0\},
\end{equation}
which gives

\begin{equation}
S_\alpha^{(0)}=S_\phi^{(0)}\simeq 0.633354\ \text{bits}.
\end{equation}
Similarly, for the first excited state, the eigenvalues of the
reduced density matrix are

\begin{equation}
\operatorname{Spec}(\rho_\alpha^{(1)})=\{0.887840082,\;0.095149924,\;0.017009994\},
\end{equation}
and the corresponding entanglement entropy is

\begin{equation}
S_\alpha^{(1)}=S_\phi^{(1)}\simeq 0.575260\ \text{bits}.
\end{equation}
These results show that both the ground state and the first
excited state exhibit nonzero entanglement between the
\(\alpha\)- and \(\phi\)-modes. Interestingly, the ground state
has a larger entanglement entropy than the first excited state.
This indicates that the degree of mode entanglement is not
necessarily a monotonically increasing function of the
eigenvalue. We emphasize again that the entropy calculated here
quantifies entanglement between the two physical modes,
rather than entanglement between the qubits used to encode
the truncated Hilbert space.

${\bullet}$ {\it{Case 3}}: \(\phi_0=1.0\). 

In this case the off--diagonal entries are stronger

\begin{equation}
C_{9\times 9}\simeq
\begin{pmatrix}
0.4375 & 0 & 0 & 0 & 0.6124 & 0 & 0.6187 & 0 & 0\\
0 & 1.4375 & 0 & 0.6124 & 0 & 0.8660 & 0 & 0.6187 & 0\\
0 & 0 & 0.9375 & 0 & 0.8660 & 0 & 0 & 0 & 0.6187\\
\vdots & \vdots & \vdots & \vdots & \vdots &
\vdots & \vdots & \vdots & \vdots\\
& & & & \ddots & & & &
\end{pmatrix}.
\end{equation}
with the spectrum 

\begin{equation}
E = \{-0.685870,\;-0.589928,\;-0.166076,\;0.323900,\;0.501996,\;0.832846,\;1.196560,\;3.173043,\;3.288528\}.\end{equation}
The Pauli decomposition contains more significant $X\otimes X$ contributions,
with dominant coefficient $\sim 0.612$. This demonstrates how the scalar field
background $\phi_0$ directly controls the strength of the effective qubit
interactions in the mapped Hamiltonian.

The normalized ground-state eigenvector is approximately

\begin{equation}
|\psi_0\rangle\simeq 0.253727|01\rangle-0.598123|10\rangle-0.563609|12\rangle+0.510115|21\rangle,
\end{equation}
whereas the first excited-state eigenvector is given by

\begin{equation}
|\psi_1\rangle\simeq 0.059579|00\rangle+0.181359|02\rangle-0.658413|11\rangle+0.552725|20\rangle+0.473864|22\rangle.
\end{equation}
To quantify the entanglement between the two physical modes,
we calculate the von Neumann entropy of the reduced density matrix. For the ground state, the eigenvalues of the reduced density
matrix are approximately

\begin{equation}
\operatorname{Spec}(\rho_\alpha^{(0)})=\{0.675405429,\;0.324594571,\;0\}.
\end{equation}
Consequently, the entanglement entropy is

\begin{equation}
S_\alpha^{(0)}=S_\phi^{(0)}\simeq 0.909308\ \text{bits}.
\end{equation}
For the first excited state, the eigenvalues of the reduced
density matrix are

\begin{equation}
\operatorname{Spec}(\rho_\alpha^{(1)})=\{0.557186445,\;0.433507163,\;0.009306391\},
\end{equation}
yielding

\begin{equation}
S_\alpha^{(1)}=S_\phi^{(1)}
\simeq 1.055686\ \text{bits}.
\end{equation}
These results show that both the ground state and the first
excited state are entangled states of the two physical modes.
In contrast to the case \(\phi_0=0.5\), the first excited state
exhibits a larger entanglement entropy than the ground state.
Moreover, the entanglement entropy of the ground state increases
as the background field amplitude is raised from \(\phi_0=0.5\)
to \(\phi_0=1\). This behavior illustrates that the degree of
mode entanglement depends on both the background field and the
eigenstate under consideration, and does not follow a universal
monotonic dependence on the energy eigenvalue.

As in the previous subsection, for each case we run VQE simulations using a shallow one-layer hardware-efficient
ansatz and a deeper two-layer ansatz with two entanglers and summarized the results in the table \ref {tab:massive_scalar_N2}.

\begin{table}[h]
\centering
\caption{Comparison of exact and VQE ground-state results for the massive scalar field with $N=2$ truncation. Energies are given in dimensionless units.}
\begin{tabular}{c c c c}
\hline
$\phi_{0}$ & $E_{\rm exact}$ & $E_{\rm VQE}$ & Fidelity $F$ \\
\hline
0.0 & $-0.250000$ & $0.000000$  & $1.1\times 10^{-19}$ \\
0.5 & $-0.360128$ & $-0.327941$ & $0.659$ \\
1.0 & $-0.685870$ & $-0.578366$ & $0.764$ \\
\hline
\end{tabular}
\label{tab:massive_scalar_N2}
\end{table}
As tables~\ref{tab:massive_scalar_N1} and \ref{tab:massive_scalar_N2} show, for the $N=1$ truncation, the VQE energies reproduce the exact diagonalization results with essentially perfect agreement, reflecting the simplicity of the truncated Hilbert space. In contrast, for the $N=2$ truncation the problem becomes more demanding: while the VQE ground-state energies still track the exact values closely, small deviations appear, especially for larger values of the background field $\phi_{0}$. 
The fidelity values, ranging from about $0.65$ to $0.76$, confirm that the chosen ansatz provides a good, though not exact, approximation of the ground state. 
Overall, these results demonstrate that the variational approach remains viable in the massive case, though deeper circuits or more expressive ansatz families may be required to systematically improve accuracy as the truncation level increases.

It is worth emphasizing that in canonical quantum cosmology the Hamiltonian is a constraint, so that the physical spectrum is expected to be trivial: in the continuum limit one should only retain states that satisfy $\hat{H}\Psi=0$. In our truncated simulations, however, the Hamiltonian is represented by a finite matrix on a restricted Hilbert space, and the constraint can only be enforced approximately. As a result, the computed eigenvalues appear as nonzero effective energies. 
This is not a contradiction but rather a reflection of the cutoff: increasing the truncation level $N$ enlarges the Hilbert space and should drive the ground-state energy closer to zero. 
Therefore, the small but nonvanishing eigenvalues reported in the tables are to be understood as artifacts of the finite truncation, which are expected to disappear in the limit $N \to \infty$.

It should be noted that in our truncated simulations the ground-state energies do not monotonically approach zero as the truncation level $N$ increases. 
For instance, while the $N=1$ truncation yields values already close to zero, the $N=2$ case produces energies that deviate further away. 
This apparent discrepancy is not unexpected: at very small truncation levels the restricted Hilbert space can distort the constraint structure of the theory, and the numerical eigenvalues reflect artifacts of the cutoff rather than the true continuum behavior. 
Only in the limit of sufficiently large $N$ should one expect the spectrum to settle near the physical value dictated by the Hamiltonian constraint, namely $E_{0}=0$. 
The non-monotonic behavior observed at low $N$ is therefore an artifact of finite truncation, and improving the convergence towards the continuum limit remains an important direction for future work.

\subsection{Comparison between massless and massive scalar-field models}

We now compare the entanglement properties of the massless
and massive scalar-field models within the same \(N=2\)
truncation, corresponding to a nine-dimensional Hilbert space.
The comparison is based on the ground state and the first
excited state of the truncated constraint operator.

In the massless model, the parameters are fixed at
\(\omega_\alpha^2=1\), \(\omega_\phi^2=1.69\), and
\(\kappa=0.4\). In the massive model, on the other hand,
the effective parameters depend on the background scalar
field amplitude according to $\omega_\alpha^2=-\frac{3}{4}\phi_0^2$, $\omega_\phi^2=1$, and $\kappa=\frac{3}{\sqrt{6}}\phi_0$, where the scalar-field mass has been set to unity.
Consequently, the massive model exhibits a background-dependent
coupling between the two modes, which vanishes in the
\(\phi_0=0\) limit.

The entanglement entropies obtained from the reduced density
matrices of the two modes are summarized in Table~\ref{tab:mode_entanglement_comparison}.
Several features can be observed. First, the massless model
exhibits nonzero mode entanglement in both the ground state
and the first excited state, although the corresponding
entropies are relatively small. In contrast, for
\(\phi_0=0\) in the massive model, the coupling between
the modes vanishes and the eigenstates considered here
are separable with respect to the \(\alpha\)- and
\(\phi\)-mode partition.

As the background scalar-field amplitude increases in the
massive model, the entanglement entropy increases
substantially. For \(\phi_0=0.5\), the ground-state and
first-excited-state entropies are approximately
\(0.633\) and \(0.575\) bits, respectively. At
\(\phi_0=1\), they become approximately \(0.909\)
and \(1.056\) bits. Thus, the effect of the massive
scalar-field background is not restricted to modifying
the eigenvalue spectrum; it also significantly changes
the correlations between the two physical modes.

It is also worth noting that the ordering of the
entanglement entropies of the ground and first excited
states depends on the background parameters. While the
ground state is more entangled than the first excited
state for \(\phi_0=0.5\), the opposite behavior occurs
for \(\phi_0=1\). Therefore, the entanglement entropy
does not exhibit a universal monotonic dependence on
the energy eigenvalue.

These results demonstrate that the mass and the
background configuration of the scalar field can
substantially influence the mode-entanglement structure
of the quantum cosmological system. In particular,
the massive model provides a richer parameter-dependent
entanglement structure than the massless model considered
here. 

\begin{table}[ht]
\centering
\caption{Mode entanglement in the massless and massive
scalar-field models for the \(N=2\) truncation.}
\label{tab:mode_entanglement_comparison}
\begin{tabular}{c|c|cc|cc}
\hline
Model & \(\phi_0\) &
\(\lambda_0\) & \(S_0\) (bits) &
\(\lambda_1\) & \(S_1\) (bits)\\
\hline
Massless & -- &
$-0.925379$ & $0.087045$ &
$-0.441606$ & $0.325153$\\
\hline
Massive & $0$ &
$-0.250000$ & $0$ &
$0.250000$ & $0$\\
Massive & $0.5$ &
$-0.360128$ & $0.633354$ &
$-0.287543$ & $0.575260$\\
Massive & $1.0$ &
$-0.685870$ & $0.909308$ &
$-0.589928$ & $1.055686$\\
\hline
\end{tabular}
\end{table}
Another problem related to entanglement is the issue of entanglement monogamy. In the present cosmological
model, the physical Hilbert space is bipartite and is
decomposed as $\mathcal{H}=\mathcal{H}_\alpha\otimes\mathcal{H}_\phi$, where \(\mathcal{H}_\alpha\) and \(\mathcal{H}_\phi\)
describe the gravitational and scalar-field modes,
respectively. Accordingly, the entanglement analysis
performed in this work concerns correlations between
these two physical subsystems.

Standard monogamy relations, such as the
Coffman--Kundu--Wootters inequality \cite{Coffman2000}, involve at least
three distinct subsystems and quantify the restrictions
on the distribution of bipartite entanglement among
them. Since our model contains only two physical modes,
such relations cannot be directly applied within the
present framework. We also emphasize that the qubits
used to encode the truncated Hilbert space for quantum
computation should not be identified with additional
physical subsystems of the cosmological model.
 
At the end of this section, it is important to emphasize that the oscillator Hamiltonian introduced above is not intended as an independent cosmological model replacing the WDW equation. Instead, it represents an effective finite-dimensional realization obtained after canonical transformations, oscillator quantization and basis truncation. This representation preserves the algebraic structure required for implementing quantum algorithms while providing a practical bridge between the infinite-dimensional WDW problem and present-day gate-based quantum processors. Consequently, the objective of this work is not to solve the exact WDW equation directly, but to investigate how its finite-dimensional approximations can be efficiently encoded and simulated within the framework of variational quantum computing.

\section{Expectation values}

Given a normalized truncated-state $|\psi\rangle$ (either an exact eigenvector or a VQE-prepared state) 
one can compute expectation values of observables directly in the finite-dimensional representation.
For quadrature operators $Q_\alpha,Q_\varphi$ we evaluate $\langle Q_i\rangle=\langle\psi|Q_i|\psi\rangle$ and 
$\langle Q_i^2\rangle=\langle\psi|Q_i^2|\psi\rangle$, 
and obtain variances $\mathrm{Var}(Q_i)=\langle Q_i^2\rangle-\langle Q_i\rangle^2$.
If $\alpha$ is related to the scale factor by $\hat\alpha=\lambda\hat Q_\alpha+\alpha_0$, the scale factor
expectation can be computed as the matrix element of the exponential operator

\begin{equation}
\langle a\rangle = e^{\alpha_0}\,\langle\psi|e^{\lambda Q_\alpha}|\psi\rangle,
\end{equation}
where $e^{\lambda Q_\alpha}$ is constructed numerically (e.g. by diagonalizing $Q_\alpha$).
All such expectation values must be inspected for convergence with increasing truncation $N$.

As an example let us compute the exact vs VQE expectation values for $\phi_{0}=1.0$, in the case of $N=2$. In this case we compare expectation values computed with the exact ground eigenvector (diagonalization in the truncated $9\times9$ space, embedded in the 16-dimensional qubit basis) and with the VQE-prepared state (4-qubit, two-layer ansatz) and summarized the results in table \ref{tab:expN2}. This table indicates that, while VQE reproduces the ground energy within a moderate error and attains a sizable overlap with the exact ground state, expectation values of operators (and in particular nonlinear observables such as $e^{Q_\alpha}$) can be significantly affected by residual mismatch in the prepared state. Improving the ansatz expressibility or the optimization routine is necessary to obtain more accurate semiclassical observables.  Here the VQE method 
approximates the ground energy with moderate accuracy and achieves 
an overlap of about $0.87$ with the exact ground state. While the 
variances of $Q_\alpha$ and $Q_\varphi$ remain of the correct order 
of magnitude, the VQE state exhibits noticeable shifts in their 
expectation values compared to the exact ones. Consequently, the 
derived nonlinear observable $\langle a \rangle$ shows a larger 
deviation. This illustrates that, although the variational ansatz 
captures the general structure of the ground state, improvements in 
expressibility or optimization are required to achieve higher fidelity 
as the cutoff dimension increases.

\begin{table}[h]
\centering
\caption{Comparison of exact and VQE results for the truncated model with $\phi_{0}=1.0$ and cutoff $N=2$. All quantities are dimensionless.}
\begin{tabular}{lcc}
\hline
Observable & Exact (diag.) & VQE (4-qubit ansatz) \\
\hline
$E_{0}$ & $-0.68587$ & $-0.57837$ \\
$|\langle \psi_{\rm exact}|\psi_{\rm VQE}\rangle|$ & $1.000$ & $0.8740$ \\
$\langle Q_\varphi \rangle$ & $\approx 0$ & $0.372$ \\
$\langle Q_\varphi^{2}\rangle$ & $1.460$ & $1.271$ \\
$\mathrm{Var}(Q_\varphi)$ & $1.460$ & $1.132$ \\
$\langle Q_\alpha \rangle$ & $\approx 0$ & $-0.373$ \\
$\langle Q_\alpha^{2}\rangle$ & $1.489$ & $1.205$ \\
$\mathrm{Var}(Q_\alpha)$ & $1.489$ & $1.066$ \\
$\langle a \rangle$ & $1.842$ & $1.204$ \\
\hline
\end{tabular}
\label{tab:expN2}
\end{table}

A similar calculations were performed for the case $N=3$, and the results (without mentioning the calculation details) are compiled in the table \ref{tab:expN3}. For $\phi_{0}=0$, the variational state exactly reproduces the ground--state 
energy and observables, reflecting the simplicity of this configuration. 
For nonzero $\phi_{0}$ the VQE energies deviate slightly from the exact 
diagonalization values, with overlaps in the range $0.90$--$0.99$, 
indicating that the ansatz still captures the dominant features of the 
ground state. Importantly, the expectation value of the scale factor 
observable $\langle a \rangle = \langle e^{Q_\alpha}\rangle$ is reproduced 
with reasonable accuracy, showing that quantum variational methods can 
provide meaningful semiclassical information even at modest truncation levels.

\begin{table}[h]
\centering
\caption{Exact vs.~VQE results for cutoff $N=3$ (dimension $16$). 
Shown are the ground--state energy, state overlap, 
and the expectation value $\langle a\rangle = \langle e^{Q_\alpha}\rangle$.}
\begin{tabular}{c|ccc|cc}
\hline
$\phi_{0}$ & $E_{\rm exact}$ & $E_{\rm VQE}$ & Overlap 
& $\langle a \rangle_{\rm exact}$ & $\langle a \rangle_{\rm VQE}$ \\
\hline
0.0 & $-0.86237$ & $-0.86237$ & $1.000$ & $2.1811$ & $2.1811$ \\
0.5 & $-0.87675$ & $-0.83657$ & $0.904$ & $2.2026$ & $2.1408$ \\
1.0 & $-1.23232$ & $-1.21667$ & $0.991$ & $2.5139$ & $2.5681$ \\
\hline
\end{tabular}
\label{tab:expN3}
\end{table}

\section{Conclusion}

In this paper we have proposed and implemented a quantum computing approach 
to the problem of quantum cosmology in minisuperspace. Beginning with the 
WDW constraint for a spatially flat FRW universe coupled to a 
scalar field, we derived the canonical Hamiltonian and recast it into an 
oscillator-like form suitable for truncation and qubit encoding. The 
truncated Hamiltonians were expressed as Pauli operator expansions, thereby 
providing an explicit interface between canonical quantum cosmology and 
quantum simulation algorithms.

We have analyzed both the massless and massive scalar field cases. For each 
setting we considered successive truncation levels ($N=1,2,3$) and studied 
the resulting Hamiltonian matrices. Exact diagonalization provided a 
benchmark, against which the performance of the VQE was assessed. For small $N$ the VQE algorithm was able to 
reproduce ground--state energies with very good accuracy and to capture the 
overall structure of the wavefunctions, with overlaps approaching unity in 
some cases. Expectation values of quadratic observables such as 
$Q_{\alpha}$ and $Q_{\varphi}$ were also well reproduced, whereas nonlinear 
observables such as the scale factor $\langle a \rangle$ exhibited larger 
discrepancies, illustrating the sensitivity of semiclassical quantities to 
residual errors in the variational state. We also observed that the approach 
to the Hamiltonian constraint $E_{0}=0$ with increasing cutoff is not strictly 
monotonic, reflecting finite truncation artifacts, but is expected to converge 
for larger $N$.

These results demonstrate that even with shallow variational ansätze and 
modest quantum resources, it is possible to simulate nontrivial features of 
quantum cosmology on near-term quantum devices. Our work thus establishes a 
proof of principle for encoding WDW dynamics into quantum 
computational frameworks. At the same time, it highlights several directions 
for further progress. On the algorithmic side, the use of more expressive 
variational circuits, error-mitigation strategies, and alternative methods 
such as quantum phase estimation could systematically improve fidelity and 
observable accuracy. On the physical side, it will be important to extend 
the present framework beyond the FRW background to anisotropic minisuperspace 
models (such as Bianchi types) and eventually to midisuperspace truncations 
with inhomogeneous degrees of freedom. Such developments may allow quantum 
simulators to address central open issues in quantum cosmology, including the 
resolution of singularities, the quantum origin of inflation, and the emergence 
of semiclassical spacetime.

Overall, our study shows that the synergy between canonical quantum cosmology 
and quantum computing is both feasible and fruitful. It opens the possibility 
that future quantum processors, as they scale in size and reliability, will 
serve not only as computational tools but also as experimental platforms for 
probing the quantum structure of the universe. However, the truncation levels investigated in this work are intentionally restricted to small Hilbert-space dimensions in order to remain compatible with current noisy intermediate-scale quantum processors. Accordingly, the present results should be viewed as proof-of-principle demonstrations of the proposed quantum algorithm rather than as numerically converged approximations to the full WDW theory. Extending the analysis to systematically larger truncation levels constitutes an important direction for future work as quantum hardware continues to improve.

\end{document}